\documentclass[conference]{IEEEtran}
\IEEEoverridecommandlockouts
\usepackage{cite}
\usepackage{amsmath,amssymb,amsfonts}
\usepackage{algorithmic}
\usepackage{graphicx}
\usepackage{textcomp}
\usepackage{xcolor}
\usepackage{soul}
\usepackage{comment}
\usepackage{flushend}
\sethlcolor{white}

\def\BibTeX{{\rm B\kern-.05em{\sc i\kern-.025em b}\kern-.08em
    T\kern-.1667em\lower.7ex\hbox{E}\kern-.125emX}}
    
\begin{document}

\title{A Saturation-aware Model for Adaptive Gain Control in Seismic Signal-based Elephant Detection\\
}

\author{\IEEEauthorblockN{1\textsuperscript{st} Jaliya L. Wijayaraja}
\IEEEauthorblockA{\textit{University of Kelaniya}, Sri Lanka \\
jaliya.wijayaraja@gmail.com}
\and

\IEEEauthorblockN{2\textsuperscript{nd} Malitha N. Wijesundara}
\IEEEauthorblockA{\textit{Sri Lanka Institute of Information Technology}, Sri Lanka \\
malitha.w@sliit.lk}
\and
\IEEEauthorblockN{3\textsuperscript{rd} Rasanga Malshan Edirisinghe}
\IEEEauthorblockA{\textit{Sri Lanka Institute of Information Technology}, Sri Lanka \\
rasanga.e@sliit.lk}
\and
\IEEEauthorblockN{4\textsuperscript{th} Janaka L. Wijekoon}
\IEEEauthorblockA{\textit{College of Science and Engineering, Flinders University}}
South Australia, 0000-0001-6092-3366}

\maketitle

\begin{abstract}
Human--elephant conflict urges a need for reliable, long-range early warning systems. Though seismic signal-based elephant detection is a promising approach, conventional geophone-based systems are constrained by gain-dependent dynamic-range limitations, restricting reliable signal acquisition across varying elephant-to-sensor distances. This study proposes an Adaptive Geophone-Sensor Interface (AGSI) to address this issue using a saturation-aware adaptive gain control approach. The proposed AGSI supersedes a previously developed geophone-sensor interface by supporting adaptive front-end configuration for saturation-aware signal acquisition. The AGSI is supported by a Saturation Identification Model, which was developed to determine whether saturated seismic signal segments are associated with elephant footfall activity rather than non-elephant seismic disturbances. The \hl{saturation identification model of the AGSI was evaluated} using time- and frequency-domain features that were extracted from real-world seismic data collected under controlled, natural habitat, and HEC-prone field conditions. Thresholding, linear discriminant analysis, and linear support vector machine models were evaluated using stratified five-fold cross-validation. The best-performing model, a linear support vector machine using the four most significant features, achieved an accuracy of 97.05\% and a macro F1 score of 0.947.
\end{abstract}


\section{Introduction}
Human–elephant conflict (HEC) remains a major wildlife management and conservation challenge in Asian tropical regions, particularly in Sri Lanka, where annual elephant mortality has been reported to range between 200 and 400 deaths [1], [2]. As mitigation strategies increasingly shift toward human–elephant coexistence \cite{van2022human,wijayaraja2025event,rastogi2025promoting}, reliable early detection of elephant presence has become essential for issuing timely warnings and reducing conflict-prone encounters. Early elephant detection methods, including vision \cite{madhav2026vision, ravikumar2020layered}, acoustic \cite{zeppelzauer2013acoustic,bjorck2019automatic}, and infrasonic-based methods \cite{prince2014surveillance} have shown promising accuracy. However, they are often constrained by signal obstruction and long-term deployment challenges in tropical field conditions \cite{wijayaraja2024toward}. In contrast, seismic sensing using geophones provides a simple, rugged, and non-invasive alternative for long-range elephant detection.

Prior studies have theoretically demonstrated that elephant-induced footfall seismic signals can propagate over considerable distances and remain instrumentally detectable above ambient noise at ranges of up to 32 km under viable conditions \cite{o2000seismic}. However, elephant locomotion and low-frequency vocalization generate seismic components commonly concentrated around 20 Hz, a frequency region with comparatively lower ambient seismic noise \cite{o2000seismic,o2001exploring}. Therefore, practical seismic signal-based elephant detection systems remain constrained by gain-dependent dynamic-range limitations. 

High-gain configurations improve sensitivity to weak long-range seismic signals but may cause saturation at close ranges, whereas lower-gain configurations reduce saturation but may fail to capture low-amplitude distant signals \cite{wijayaraja2024toward}. Therefore, fixed-gain or manually adjusted geophone interfaces may not ensure reliable seismic signal acquisition across the full operational detection range.

Addressing this limitation, this study: (1) proposes an Adaptive Geophone-Sensor Interface (AGSI) extending the geophone-sensor interface introduced in our previous work \cite{wijayaraja2024toward} with saturation-aware adaptive gain control; and (2) introduces a lightweight Saturation Identification Model to distinguish saturated elephant footfall signal segments from non-trigger seismic events and disturbances. The proposed approach is evaluated using real-world seismic data collected under controlled, natural-habitat, and HEC-prone field conditions. 

%Overall, this study contributes a saturation-aware adaptive gain control strategy for improving full-range seismic signal acquisition in geophone-based elephant early warning systems.

\section{Background and Related Work}

%Building on the potential of seismic sensing for long-range elephant detection, existing studies can be broadly categorized according to their acquisition platforms: sound-card-based systems, seismometer-based systems, and custom embedded sensing systems. Early sound-card and seismometer-based studies established the feasibility of acquiring elephant-induced seismic signals associated with locomotion and vocalization  \cite{wood2005using,o2000seismic}, and informed later seismic classification studies \cite{szenicer2022seismic,steinmann2025decoding}. However, their contribution was primarily experimental, with limited suitability for continuous field deployment in HEC-prone environments. This limitation has motivated a shift toward custom embedded sensing systems for practical elephant early warning applications, with their reported performance summarized in Table~\ref{tbl:embedded_seismic_elephant_detection_studies}

\begin{table*}[!t]
\caption{Summary of existing embedded seismic signal-based elephant detection studies. Abbreviations: L: locomotion/footfall; V: vocalization; NR: not reported.}
\begin{center}
\begin{tabular}{|c|c|c|c|c|c|}
\hline
Study & Ref. & Seismic Source & Gain Configuration & Max. Detection Range & Accuracy \\
\hline
Parihar 2020 & \cite{parihar2021seismic} & L & NR & 40 m & 85.5--93.69\% \\
\hline
Fernando 2020 & \cite{fernando2020gaja} & L & NR & 3--5 m & 100\% \\
\hline
Zetterqvist 2023 & \cite{zetterqvist2023elephant} & L & NR & 40 m & 99.9\% \\
\hline
Thilakarathne 2022 & \cite{thilakarathne2022prototype} & L & 72.8 dB & NR & 93\% \\
\hline
Parihar 2022 & \cite{parihar2022variational} & L & NR & NR & 73\% \\
\hline
Costa 2023 & \cite{costa2023detection} & V & Manual variable gain: 3000--6000 & NR & 97.05\% \\
\hline
Chandan 2024 & \cite{chakraborty2024gajgamini} & L & Fixed $\times$10 & 1--25 m & 98.03\% \\
\hline
Deb 2025 & \cite{deb2025implementation} & L & NR & 2 m & 80\% \\
\hline
Parihar 2025 & \cite{parihar2025hybrid} & L & NR & NR & 77.89\% \\
\hline
Ramesh 2024 & \cite{tv2024seismic} & L & 101 per stage; two stages & NR & NR \\
\hline
Goderik 2024 & \cite{goderik2024seismic} & L & 1--64; used 32 & 8--30 m & 89\% \\
\hline
Bergren 2019 & \cite{bergren2019portable} & V; no field test & 2--229 & NR & NR \\
\hline
Wijayaraja 2024 & \cite{wijayaraja2024toward} & L & 580, 940, 25,911 & 155.6 m & 99.5\% \\
\hline
Wijayaraja 2025 & \cite{wijayaraja2025event} & L & 35, 580, 28,911 & 155.6 m & 70--99\% \\
\hline
\end{tabular}
\label{tbl:embedded_seismic_elephant_detection_studies}
\end{center}
\end{table*}

Embedded-system-based elephant detection studies reported detection ranges from 1 m to 155.6 m with accuracies ranging from 70\% to 100\%, as shown in Table~\ref{tbl:embedded_seismic_elephant_detection_studies}, due to differences in sensing hardware, gain configuration, field conditions, and evaluation settings. For example, the study presented in \cite{wijayaraja2025event} achieved accuracies of 99\%, 73\%, and 70\% in controlled, natural habitat, and HEC-prone village settings, respectively, with detection ranges of up to 155.6 m and 140 m under controlled and natural conditions. However, system performance was evaluated with the motive of higher detection accuracy and maximum range, while acquisition reliability across varying elephant–sensor distances was assumed to be sufficient under the three tested fixed-gain settings. However, the system has not yet been evaluated for its ability to capture usable seismic signals automatically across its full operational range. Such limitation is significant when considering the role of gain control in geophone-based seismic acquisition. 

As summarized in Table~\ref{tbl:gain_distance_behavior}, the geophone-sensor interface exhibited gain-dependent acquisition behavior across different distance ranges~\cite{wijayaraja2024toward}. Furthermore, gain-controlling strategies remain insufficiently addressed in similar works, where gains were fixed, manually selected, or experimentally configured hardware parameters. E.g., fixed gains such as 72.8 dB~\cite{thilakarathne2022prototype}, fixed $\times$10 gain~\cite{chakraborty2024gajgamini}, two amplification stages with a gain of 101 per stage~\cite{tv2024seismic}, manually selected variable-gain ranges of 3000--6000~\cite{costa2023detection}, and multi-stage gain settings in previous geophone-sensor interface systems~\cite{wijayaraja2024toward,wijayaraja2025event}. 

%Lower gain settings reduced saturation at shorter distances but failed to capture weak long-range signals, whereas higher gain settings improved long-range sensitivity but introduced saturation at closer ranges. This confirms that gain selection directly affects signal quality, usable detection range, and the reliability of subsequent classification.

\begin{table}[!t]
\caption{Gain-dependent acquisition behavior observed in the previous geophone-sensor interface~\cite{wijayaraja2024toward}.}
\begin{center}
\begin{tabular}{|c|c|c|c|}
\hline
Gain & 0--50 m & 50--100 m & 100--160 m \\
\hline
580 & Detected & Not detected & Not detected \\
\hline
940 & Detected & Detected & Not detected \\
\hline
25,911 & Saturated & Saturated & Saturated \\
\hline
\end{tabular}
\label{tbl:gain_distance_behavior}
\end{center}
\end{table}

A closer step toward adaptive acquisition was reported in~\cite{goderik2024seismic}, where a programmable gain amplifier with a gain range of 1--64 was used. However, the field experiment used a fixed gain of 32; although the system achieved 84\% classification accuracy, its reported detection range remained limited to 8--30 m. These findings indicate that programmable or variable-gain hardware alone does not ensure full-range operation; a decision mechanism is vital to determine when gain adjustment is necessary and whether a high-amplitude signal is relevant to elephant detection. Consequently, as highlighted in our previous work~\cite{wijayaraja2025event}, real-time gain adaptation across varying elephant--sensor distances remains niche. 

Automatic gain control has been widely adopted in biomedical analog front-end systems such as ECG acquisition~\cite{rovetta2017automatic,guimaraes2025analog,hsu2007feed}. In such systems, gain adjustment is commonly driven by direct signal-level indicators, including peak amplitude, ADC saturation, peak detection, level detection, or gain-decode logic. However, it's impractical to directly transfer that principle to seismic elephant detection because HEC-prone field environments contain non-elephant seismic disturbances, including human activity, other animal footfalls, vehicle-induced vibrations, and natural environmental noise~\cite{wijayaraja2025event,arnason2002properties}. 

Therefore, amplitude- or saturation-based gain control alone may incorrectly respond to irrelevant high-amplitude disturbances. Yet, a saturation-aware identification model is required to determine whether a saturated signal segment corresponds to an elephant footfall event before triggering adaptive front-end configuration. Accordingly, the following methodology introduces a saturation-aware decision mechanism capable of recognizing signal distortions, including saturation, and supporting adaptive front-end configuration for acquiring usable seismic waveforms across the operational range of adaptive seismic acquisition.

\section{Methodology}

The previously introduced geophone-sensor interface~\cite{wijayaraja2024toward} demonstrated long-range seismic elephant detection with high classification performance with a gain-dependent signal acquisition (Table~\ref{tbl:gain_distance_behavior}). To address this, an adaptive front-end configuration with a lightweight saturation identification model is introduced, enabling the sensing interface to respond to saturation-related signal conditions without any human intervention.

\subsection{Proposed Hardware System}

\begin{figure}[!t]
\centerline{\includegraphics[scale=0.3]{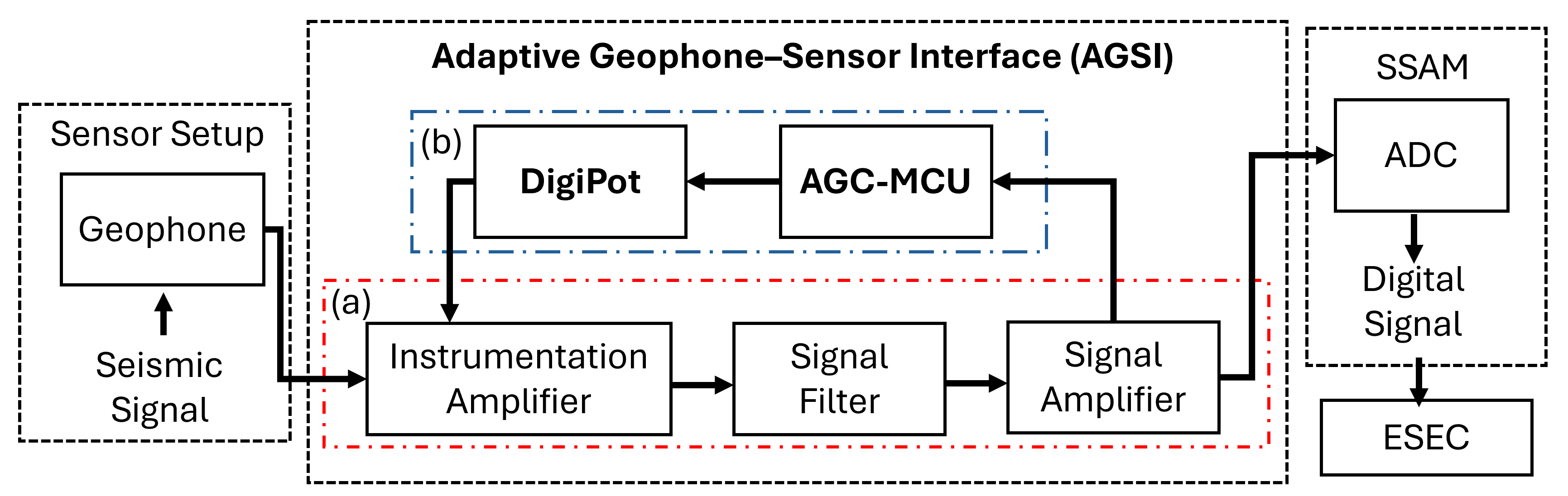}}
\caption{Proposed Adaptive Geophone-Sensor Interface}
\label{fig:agsi_architecture}
\end{figure}

\begin{figure}[!t]
\centerline{\includegraphics[scale=0.35]{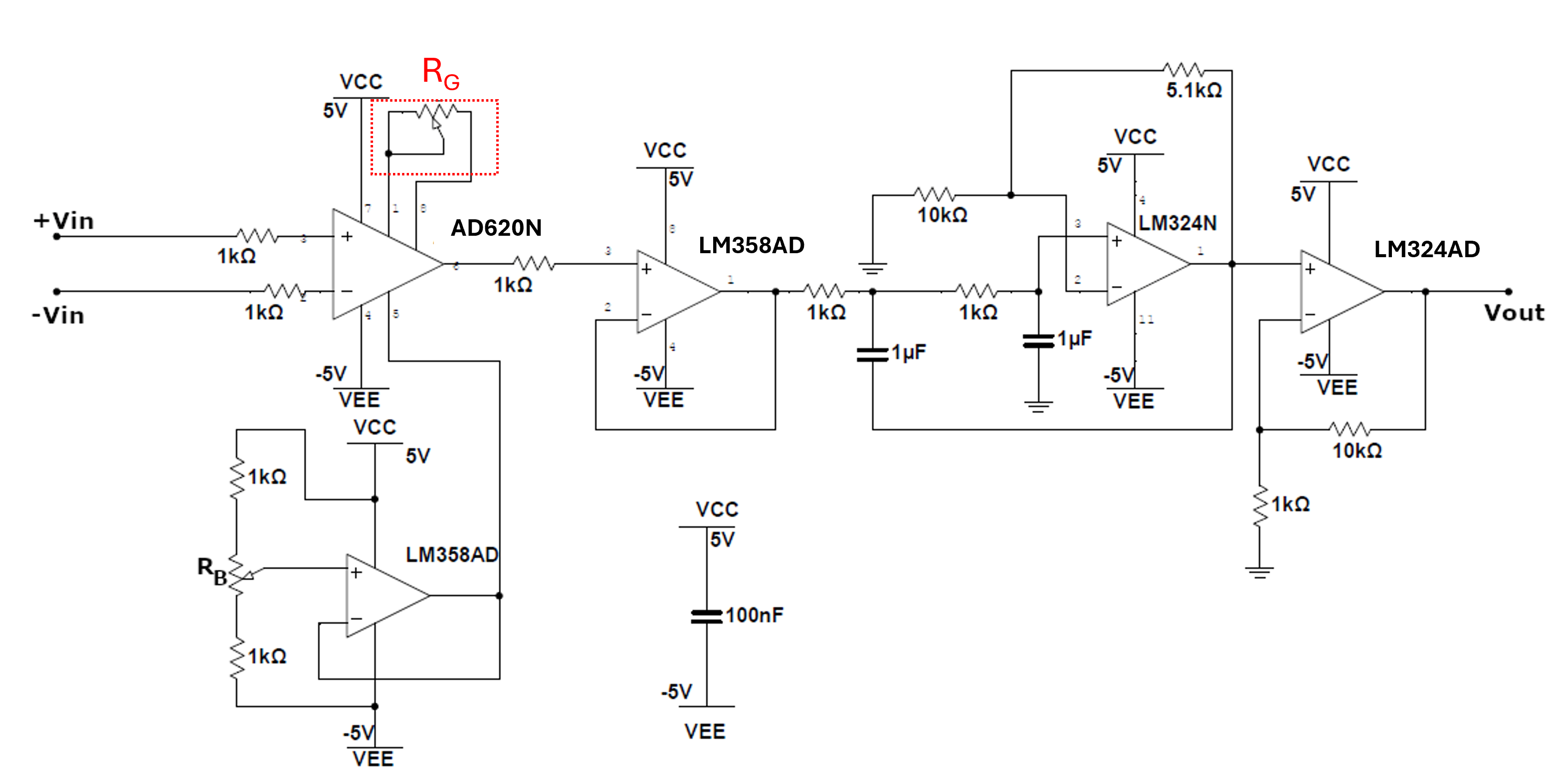}}
\caption{Geophone-Sensor Interface Schematic~\cite{wijayaraja2024toward}}
\label{fig:geophone_sensor_interface_circuit}
\end{figure}

Figure~\ref{fig:agsi_architecture} shows the hardware architecture of AGSI. The geophone senses seismic waves generated by elephant footfall events as low-amplitude analog voltage signals, which the proposed AGSI conditions for digitisation and event classification. As shown in Fig.~\ref{fig:agsi_architecture}(a), the geophone-sensor interface (GSI) introduced in~\cite{wijayaraja2024toward} consists of an AD620 instrumentation amplifier with variable gain $A_{IA}$, a second-order Butterworth low-pass filter with a cutoff frequency of 159.15 Hz and a voltage gain of 1.51, and a signal amplification stage with a fixed gain of 11. The circuit-level implementation is shown in Fig.~\ref{fig:geophone_sensor_interface_circuit}, where the gain-setting resistance $R_G$ is highlighted. Since $R_G$ controls $A_{IA}$, it serves as the primary adjustment point for the AGSI front-end gain, expressed as $A_{AGSI}=A_{IA}\times16.61$.

The extension from the GSI to the proposed AGSI is shown in Fig.~\ref{fig:agsi_architecture}(b). It consists of an Automatic Gain Control Microcontroller (AGC-MCU) and a Digital Potentiometer (DigiPot), which enable adaptive front-end configuration. During initial operation, the instrumentation amplifier is configured at its highest gain to maximize sensitivity to weak long-range seismic signals, while the amplified and filtered analog signal is provided to the AGC-MCU as feedback.

The AGC-MCU processes the feedback signal using the proposed saturation identification model to determine whether the observed saturation is associated with elephant footfall activity. This distinction is critical because high-amplitude signals may also arise from non-elephant seismic disturbances in noise-prone field environments. Therefore, the AGC-MCU is designed to avoid unnecessary gain changes caused by irrelevant seismic disturbances, supporting stable operation under real-world conditions. When relevant saturation is identified, the DigiPot adjusts $R_G$ to reduce $A_{IA}$ and, consequently, the overall AGSI gain, allowing less distorted waveform acquisition from closer-range elephant footfall events. Otherwise, the AGC-MCU maintains or restores a higher-gain configuration to preserve long-range sensitivity.

The conditioned seismic signal from the AGSI is digitized using an analog-to-digital converter, with a 10-bit ADC used in the current implementation, and then provided to the Embedded Seismic Event Classifier (ESEC). The ESEC follows the event detection and classification approach introduced in~\cite{wijayaraja2025event}, with previously reported performance summarized in Table~\ref{tbl:embedded_seismic_elephant_detection_studies}.

While the other components of the overall system are either direct hardware extensions or have been evaluated in prior studies ~\cite{wijayaraja2025event} and ~\cite{wijayaraja2024toward}, this study focuses on evaluating the previously unexplored component: the saturation identification model required for saturation-aware adaptive gain control. The following subsections describe the dataset preparation, feature extraction and selection, and model evaluation procedures used to develop and assess this model.

\subsection{Data Collection and Processing}

To develop the saturation identification model, seismic data were collected and prepared to represent four categories: non-saturated elephant footfall segments, saturated elephant footfall segments, non-saturated ambient seismic noise segments, and saturated ambient seismic noise segments. The data were collected under real-world conditions in Sri Lanka, representing controlled, natural habitat, and HEC-prone field settings. Data acquisition was performed using the data acquisition system introduced in~\cite{wijayaraja2024toward}, which includes the GSI, a microcontroller with an ADC, a single-board computer for data storage, and a battery. A 10 Hz high-sensitivity geophone with a sensitivity of 85.8 V/m/s was used for seismic sensing.

Elephant footfall data were collected from the Pinnawala Elephant Orphanage, representing controlled conditions; Kaudulla and Minneriya National Parks, representing natural elephant habitats; and the Somawathiya area, representing HEC-prone village conditions. Non-elephant seismic data were collected near a paddy-field environment in Naula, Sri Lanka. These data included human footfalls, cattle footfalls, occasional dog footfalls, and vegetation-induced vibrations, representing common non-elephant seismic disturbances in HEC-prone rural environments.

Due to the risks associated with collecting close-range data from untamed elephants, the saturated elephant footfall class included both actual and synthetically generated saturated segments. Approximately 34\% of the saturated elephant footfall segments were collected directly from close-range elephant footfalls. The remaining segments \hl{were augmented} by amplifying non-saturated elephant footfall signal segments and applying amplitude clipping at levels observed in the directly collected saturated examples. Each of the four categories contained approximately 30 seismic signal segments, resulting in a total dataset of 120 segments.

Each seismic signal segment was preprocessed using an eighth-order Butterworth low-pass filter with a cutoff frequency of 80 Hz. This filtering step was used to suppress unexpected high-frequency ambient noise, as general footfall-related seismic components are primarily concentrated below 80 Hz \cite{wijayaraja2024toward,wood2005using}. In addition, the 10 Hz natural frequency of the geophone provides mechanical attenuation of lower-frequency natural seismic disturbances\cite{wijayaraja2024toward}.

Although the dataset was initially organized into four categories, the final classification task was formulated as a binary decision to reduce the computational complexity required by the AGC-MCU. The objective was to activate adaptive gain control only when saturation was associated with elephant footfall activity, while avoiding gain changes caused by non-elephant or non-saturated conditions. Therefore, the four \hl{non-overlapping} categories were aggregated into the trigger and non-trigger conditions shown in Table~\ref{tbl:binary_class_definition}.

\begin{table}[!t]
\caption{Aggregated dataset for binary classification.}
\begin{center}
\begin{tabular}{|c|p{5.2cm}|}
\hline
Class & Category Label \\
\hline
Trigger condition & Saturated elephant footfall segment \\
\hline
Non-trigger condition & Non-saturated elephant footfall segment; non-saturated ambient seismic noise segment; saturated ambient seismic noise segment \\
\hline
\end{tabular}
\label{tbl:binary_class_definition}
\end{center}
\end{table}

\subsection{Feature Extraction and Selection}

To develop the saturation identification model, ten features from the time and frequency domains were extracted from each seismic signal segment. These features were selected to characterize signal properties associated with amplitude clipping, peak broadening, abrupt signal transitions, and spectral variation in saturated seismic waveforms. Prior to feature extraction, each raw seismic signal segment was mean-centered and normalized using max-absolute normalization, as expressed in~\eqref{eq:normalization}, where $x_{\mathrm{raw}}[i]$ denotes the raw seismic signal sample at index $i$, $x_n[i]$ denotes the corresponding normalized sample, and $\mu(x_{\mathrm{raw}})$ denotes the mean value of the raw seismic signal segment.

\begin{equation}
x_n[i] = \frac{x_{\mathrm{raw}}[i] - \mu(x_{\mathrm{raw}})}
{\max\left(\left|x_{\mathrm{raw}} - \mu(x_{\mathrm{raw}})\right|\right)}
\label{eq:normalization}
\end{equation}

The normalized signal $x_n[i]$ was then used to compute the features summarized in Table~\ref{tbl:feature_descriptions}. For features expressed as durations, widths, or intervals, sample-based measurements were converted into temporal measurements \hl{using the sampling frequency $F_s=880$ Hz, previously experimentally validated in \mbox{\cite{wijayaraja2024toward}}}. Following feature extraction, the Kruskal--Wallis test was applied to assess whether each extracted feature exhibited statistically significant differences among the considered signal classes. Features satisfying $p<0.05$ were treated as statistically significant and used to construct reduced feature subsets for evaluating the saturation classification models.

\begin{table*}[!t]
\caption{Extracted features used for saturation identification. ($N$ denotes the number of samples in the seismic signal segment, $i$ denotes the sample index, $\mathbb{I}(\cdot)$ denotes the indicator function, and $\sigma_d$ denotes the standard deviation of the first-difference values.)}
\begin{center}
\renewcommand{\arraystretch}{1.15}
\begin{tabular}{|c|p{11.5cm}|}
\hline
Feature & Description with Parameters \\
\hline
Longest Plateau Duration & Longest continuous duration for which the absolute amplitude exceeds 95\% of the maximum absolute amplitude of the normalized signal. \\
\hline
Flat-top Width & Width of the dominant peak region where the signal remains above 85\% of the peak amplitude. \\
\hline
Edge Count & Number of sharp first-difference transitions where the absolute signal difference exceeds \(2.5\sigma_d\). \\
\hline
Crest Factor (\(C\)) & Ratio of the maximum absolute peak amplitude to the root mean square value of the signal, \(C=\max(|x_n|)/\sqrt{(1/N)\sum_{i=1}^{N}x_n^2[i]}\). \\
\hline
Peak Width at High Threshold & Width of the main global peak measured above 85\% of its own peak level, without being limited only to the flat-top region. \\
\hline
Near-Max Samples Count & Number of samples for which the absolute amplitude exceeds 95\% of the maximum absolute magnitude of the normalized signal. \\
\hline
Zero-Crossing Rate (ZCR) & Normalized rate of sign changes along the signal axis, \(\mathrm{ZCR}=\frac{1}{N-1}\sum_{i=2}^{N}\mathbb{I}\left(\mathrm{sgn}(x_n[i])\neq \mathrm{sgn}(x_n[i-1])\right)\). \\
\hline
Number of Local Peaks & Total count of prominent positive and negative local peaks detected using a prominence threshold of 15\% of the peak-to-peak amplitude of the normalized signal. \\
\hline
Peak-to-Peak Interval & Time interval between the two most dominant peaks detected in the absolute signal. \\
\hline
Dominant Frequency & Frequency component with the maximum FFT magnitude after excluding the DC component. \\
\hline
\end{tabular}
\label{tbl:feature_descriptions}
\end{center}
\end{table*}

\subsection{Saturation Classification Models}

The selected features were evaluated using three classification approaches with different computational complexities. A threshold-based classifier was used as the lowest-complexity baseline. Whereas, Linear Discriminant Analysis (LDA) was considered as a statistical classification model, while a linear-kernel Support Vector Machine (SVM) was evaluated as a machine learning-based classifier. To assess the effect of feature reduction on model performance and computational suitability for the AGC-MCU, each classifier was evaluated using both the complete set of statistically significant features and the four most significant features.

Accuracy was used as the overall performance metric \hl{and was computed as in \mbox{\cite{wijayaraja2025event}} from the cross-validation predictions}. In addition, the macro F1 score was used to account for both the detection of saturated elephant footfall segments, representing the trigger condition, and the correct classification of non-trigger conditions. The macro F1 score was computed using~\eqref{eq:macro_f1}, where $F1_x$ denotes the F1 score of class $x$ was \hl{as defined in \mbox{\cite{wijayaraja2025event}}}, and $K$ denotes the number of classes.

\begin{equation}
\mathrm{Macro\text{-}F1} = \frac{1}{K}\sum_{x=1}^{K} F1_x
\label{eq:macro_f1}
\end{equation}

\hl{All models were evaluated using stratified five-fold cross-validation at the segment level using the classes in \mbox{\ref{tbl:binary_class_definition}}.} In addition, mean inference time was estimated over 20 repetitions for comparative analysis. Since inference time was measured on a computer rather than the target embedded hardware, the values were not treated as embedded execution times. Instead, a Relative Inference Index, obtained by normalizing each model's mean inference time with respect to the lowest observed mean inference time, was used for relative complexity comparison among the candidate models.

\section{Results and Discussion}

\begin{figure}[!t]
\centerline{\includegraphics[scale=0.32]{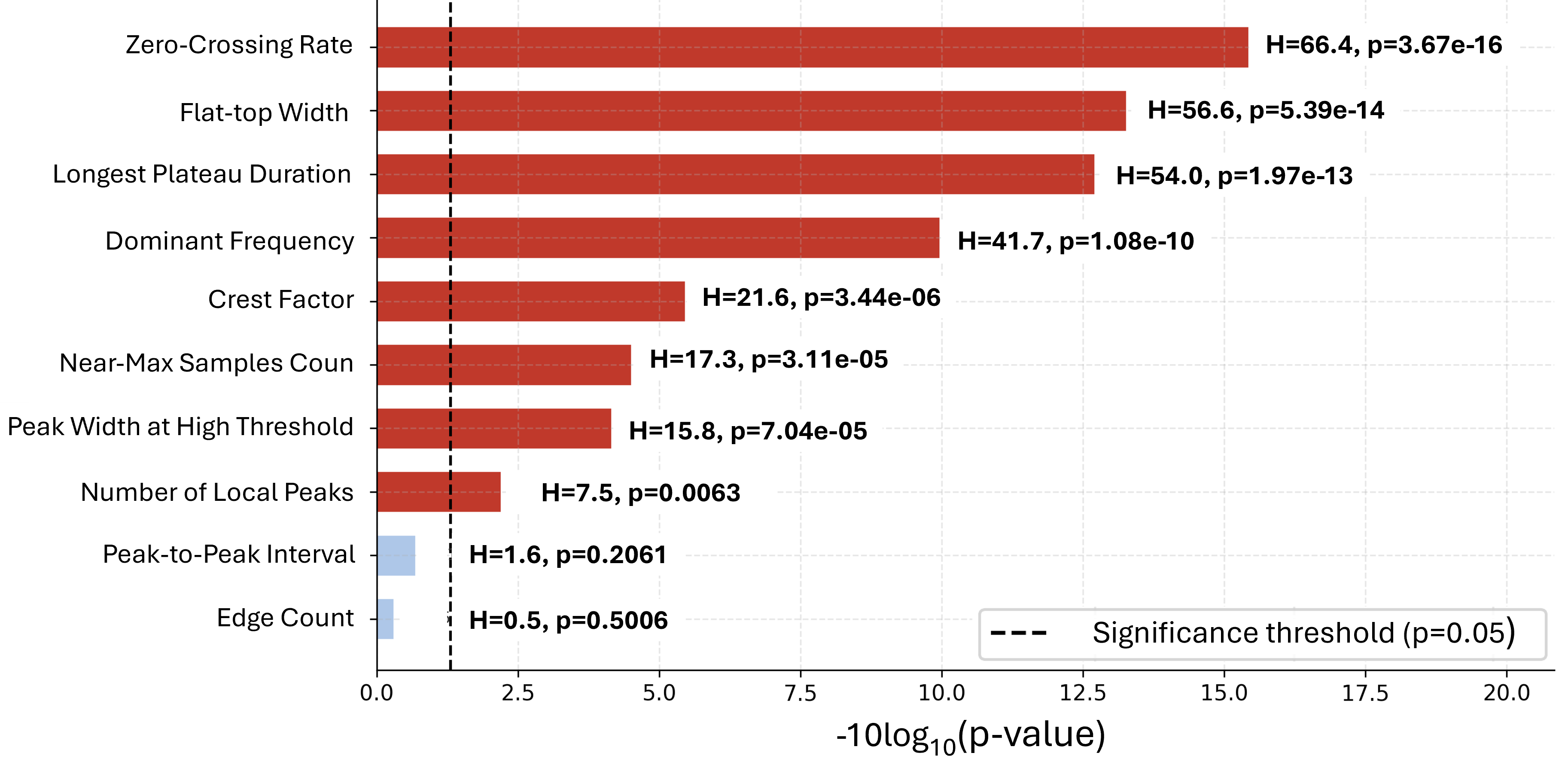}}
\caption{Kruskal--Wallis feature significance ranking based on descending H-statistic values.}
\label{fig:StatTest}
\end{figure}

The feature significance analysis was first conducted using the Kruskal--Wallis test, as shown in Fig.\ref{fig:StatTest}. The results indicate that most extracted features exhibited statistically significant differences among the considered signal classes. However, peak-to-peak interval and edge count showed comparatively low significance and were therefore excluded from subsequent model evaluation. Among the remaining features, the four most significant features showed a clear separation from the others. Therefore, in addition to evaluating the complete set of significant features, this study also evaluated a reduced feature subset containing only the four most significant features to reduce the computational complexity required by the AGC-MCU. The inclusion of zero-crossing rate and dominant frequency among the top-ranked features is consistent with prior studies that identified these measures as relevant indicators for elephant footfall classification~\cite{wijayaraja2025event,o2000seismic}.

\begin{figure}[!t]
\centerline{\includegraphics[scale=0.33]{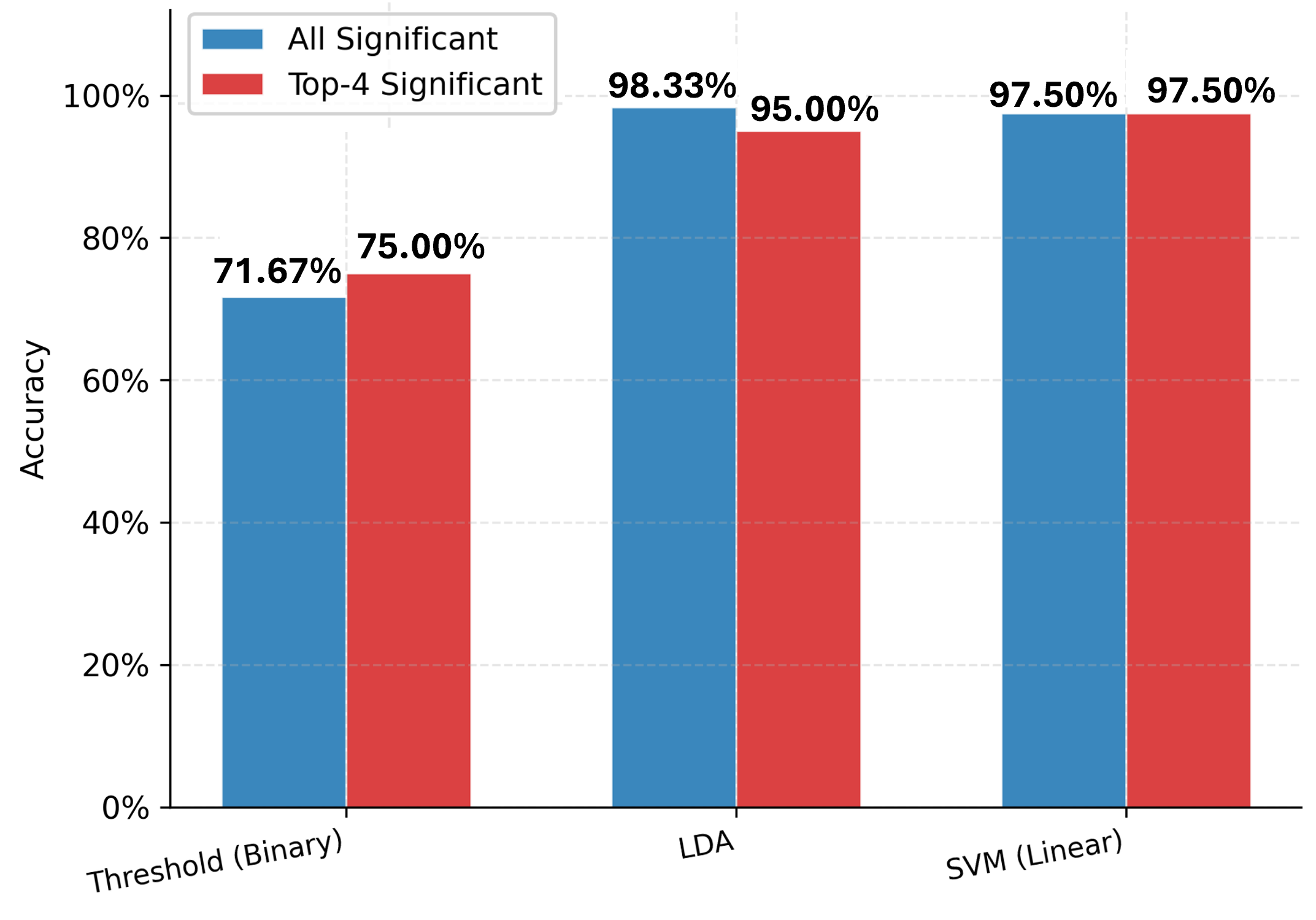}}
\caption{Classification accuracies of the evaluated models under stratified five-fold cross-validation.}
\label{fig:accuracy}
\end{figure}

\begin{figure}[!t]
\centerline{\includegraphics[scale=0.33]{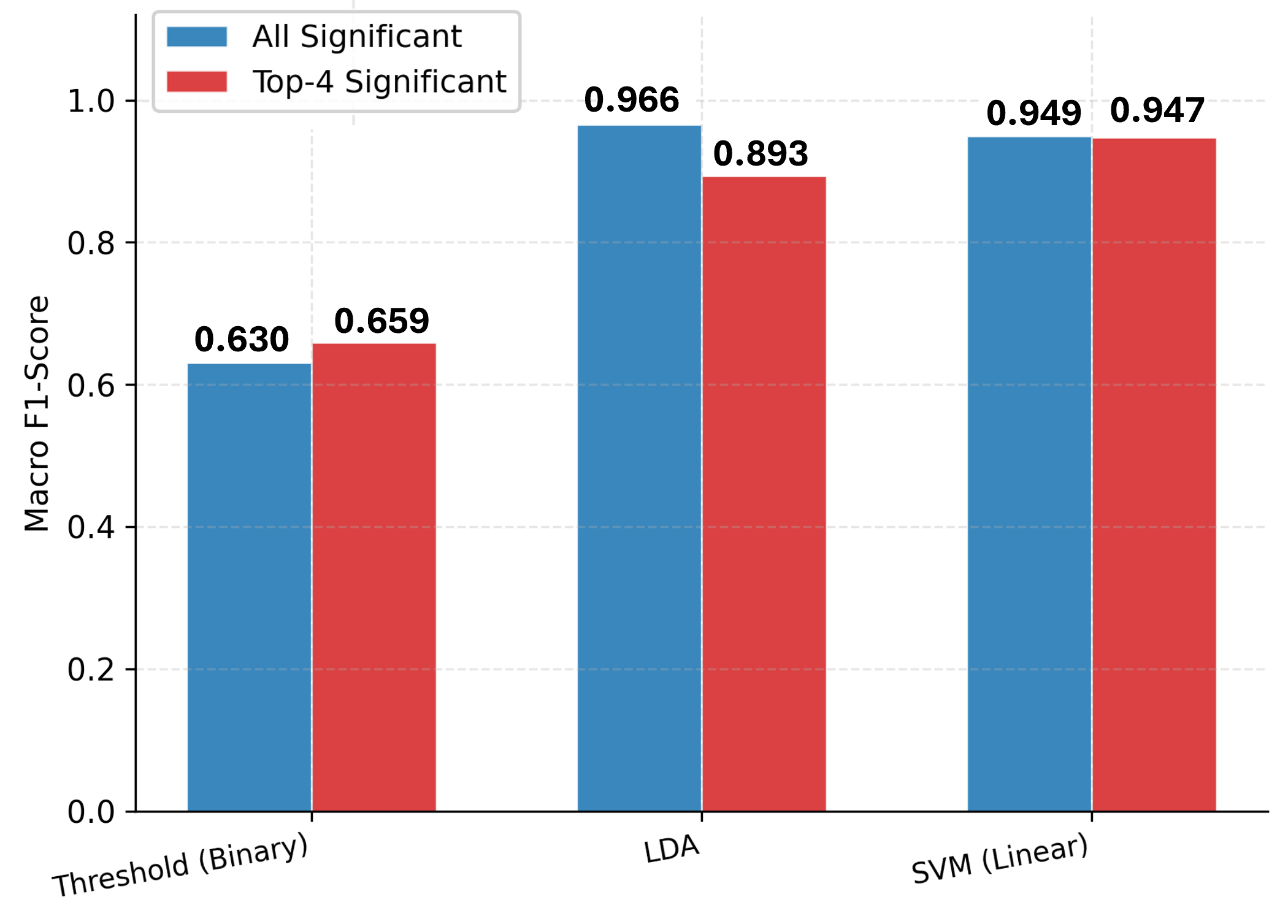}}
\caption{Macro F1 scores of the evaluated models under stratified five-fold cross-validation.}
\label{fig:F1}
\end{figure}

The classification performance of the threshold-based classifier, LDA, and SVM is presented in Fig.\ref{fig:accuracy}, while the corresponding macro F1 scores are shown in Fig.\ref{fig:F1}. The threshold-based method produced lower accuracy and macro F1 score compared with LDA and SVM, indicating that simple thresholding is insufficient to reliably distinguish saturated elephant footfall segments from non-trigger conditions. In contrast, both LDA and SVM achieved accuracies above 95\% and macro F1 scores above 0.89, demonstrating the suitability of supervised classification for saturation identification.

Feature reduction affected LDA and SVM differently. For LDA, using only the four most significant features reduced accuracy by 3.33\% and decreased the macro F1 score by 0.073. In contrast, SVM retained its performance after feature reduction, indicating that the four-feature subset preserved the discriminative information required for saturation identification while reducing the number of input features for resource-constrained embedded implementation.

The relative inference complexity of LDA and SVM is shown in Table \ref{tbl:relative_inference_complexity}. Among the evaluated models, the SVM using the four most significant features achieved the lowest mean inference time. Together with its classification performance, this result indicates that the four-feature SVM provides the best trade-off between accuracy, macro F1 score, and computational efficiency. Specifically, this model achieved an accuracy of 97.05\% and a macro F1 score of 0.947.

\begin{table}[!t]
\caption{Relative inference complexities of candidate saturation identification models}
\begin{center}
\begin{tabular}{|c|c|c|}
\hline
Model & Feature Set & Relative Inference Index \\
\hline
LDA & Significant features & 3.71 \\
\hline
SVM & Significant features & 3.38 \\
\hline
LDA & Four most significant features & 1.72 \\
\hline
SVM & Four most significant features & 1.00 \\
\hline
\end{tabular}
\label{tbl:relative_inference_complexity}
\end{center}
\end{table}

\begin{figure}[!t]
\centerline{\includegraphics[scale=0.3]{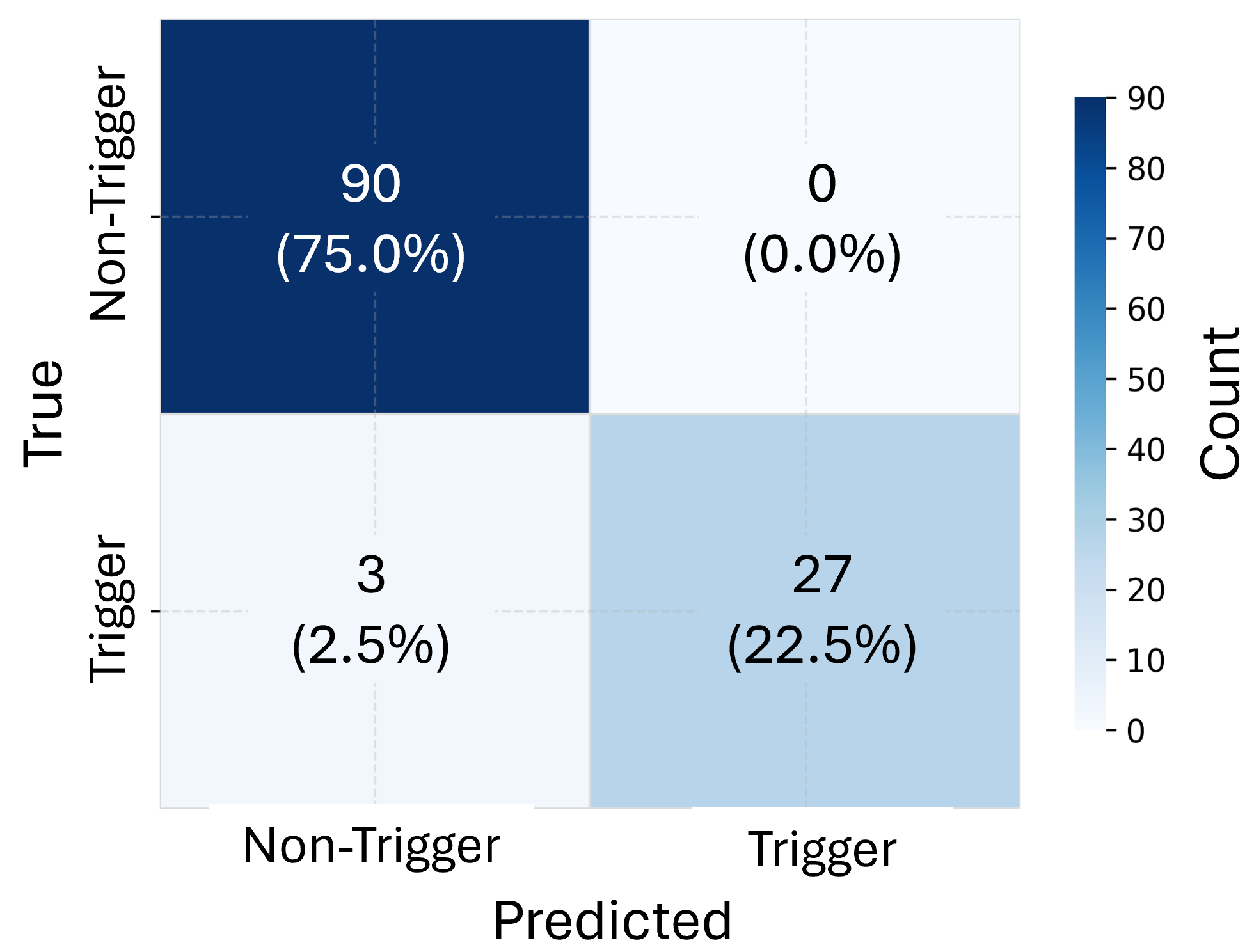}}
\caption{Confusion matrix of the selected four-feature linear SVM model.}
\label{fig:ConfMatrix}
\end{figure}

The confusion matrix of the selected four-feature SVM model is shown in Fig.\ref{fig:ConfMatrix}. The model correctly classified all non-trigger conditions and detected 27 out of 30 trigger conditions. This behavior is particularly suitable for saturation-aware adaptive gain control because false gain adjustments caused by non-trigger seismic disturbances should be minimized to maintain stable field operation. Although three trigger cases were missed, the absence of false-trigger cases indicates strong reliability in avoiding unnecessary front-end adaptation. Therefore, the four-feature SVM model was selected as the most suitable saturation identification model for supporting the proposed AGSI.

\section{Conclusion}
The proposed Adaptive AGSI, an extension of the previously introduced geophone-sensor interface, performs a saturation-aware adaptive gain control to improve full-range seismic signal acquisition in seismic signal-based elephant detection. The AGSI is capable of detecting whether saturated seismic signal segments are associated with elephant footfall activity using a saturation identification model, and the proposed system was validated using statistically significant time- and frequency-domain features. The results demonstrate that linear SVM with the four most significant features achieved the best overall trade-off between classification performance and computational suitability, with an accuracy of 97.05\% and a macro F1 score of 0.947. Further, reliable non-trigger classification indicated the model’s suitability for minimizing unnecessary gain changes caused by non-elephant seismic disturbances. \hl{A broader validation supported by field data collection, and extending AGSI to physical hardware will remain as a future work of this study.}

\bibliography{bibliography.bib}
\end{document}